# Experimental Bias-tunable Thermal Rectification in an Al/Mo/n-Si Schottky Heterostructure

Ali Sarikhani[1,*], Gregory E. Hilmas[2], David W. Lipke[2], Douglas E. Wolfe[3], Stefano Curtarolo[4], Shen J. Dillon[5], Ahmad Mirzaei[5], Yew San Hor[6], William G. Fahrenholtz[2,*]

[1] *Missouri University of Science and Technology, Materials Research Center, Rolla, MO, USA*
[2] *Missouri University of Science and Technology, Materials Science and Engineering, Rolla, MO, USA*
[3] *Pennsylvania State University, Materials Science and Engineering, University Park, PA, USA*
[4] *Duke University, Mechanical Engineering and Materials Science, Center for Extreme Materials, Durham, NC, USA*
[5] *University of California, Irvine, Materials Science and Engineering, Irvine, CA, USA*
[6] *Missouri University of Science and Technology, Physics Department, Rolla, MO, USA*

***ORCID:***

***Sarikhani**: 0000-0001-8121-0867*
***Hilmas**: 0000-0002-1611-5457*
***Lipke**: 0000-0002-4557-6690*
***Wolfe**: 0009-0004-5090-0290*
***Curtarolo**: 0000-0003-0570-8238*
***Dillon**: 0000-0002-6192-4026*
***Mirzaei**: 0000-0003-1518-9937*
***Hor**: 0000-0002-1417-4357*
***Fahrenholtz**: 0000-0002-8497-0092*

## Abstract

Controlling direction-dependent heat transport in solid-state heterostructures can be useful for thermal rectification or bias-tunable thermal management. Here, direction-dependent thermal transport was examined in an Al/Mo/n-Si Schottky junction. The structure consisted of an approximately 3 μm thick Al layer and an approximately 300 nm Mo layer deposited on a 0.5 mm thick n-type Si wafer. Room-temperature electrical measurements demonstrated rectifying behavior of the metal/semiconductor heterostructure with strong asymmetry between forward and reverse directions. Here, the forward direction corresponds to the polarity that reduces the Schottky barrier for majority-carrier transport across the Mo/n-Si junction (negative on n-Si and positive on Al), whereas the reverse direction corresponds to the opposite polarity. The average electrical resistivity was about 4 times higher in the reverse direction than in the forward direction. Without electrical bias, the heterostructure exhibited partial thermal rectification, with both the apparent thermal conductivity and the apparent thermal diffusivity being ~15% lower for the case that heat flowed from Al side to Si side than for the opposite heat flow. Moreover, the apparent thermal diffusivity for unbiased Al-to-Si heat transfer was ~20% lower than that measured for forward-biased Si-to-Al heat transfer, indicating an additional reduction in apparent thermal diffusivity relative to the forward-biased condition. The heterostructure also exhibited a negative effective Seebeck coefficient of ~-12 μV/K, consistent with a heavily doped n-type-Si-based thermoelectric response. These results show that asymmetric metal/semiconductor heterostructures can exhibit measurable direction-dependent thermal transport and that heat transfer with electrical bias provides an additional means to modulate this behavior.

* Corresponding authors: A. Sarikhani (as5kw@mst.edu), W. G. Fahrenholtz (billf@mst.edu)

## Introduction

Directional control of heat flow is central to the development of thermal rectifiers, asymmetric heat-management components, and other solid-state devices designed to control heat flow. In that context, thermal rectification, in which heat transport depends on the direction of the temperature gradient, has attracted sustained interest in both theory and experiment [1-9]. Prior work has shown that rectification can emerge from structural asymmetry, interfacial asymmetry, and nonlinear temperature-dependent transport [1-9]. Hence, heterostructures are attractive platforms for directional heat-flow control. Experimentally reported solid-state thermal rectification spans a broad range, and recent reviews have summarized rectification magnitudes across diverse solid-state platforms, including values comparable to those reported here [4]. Representative examples include reported thermal rectification values of 1.43 in oxide bulk rectifiers, 1.21 in reduced graphene oxide devices, and up to ~50% in dual-mode polyethylene nanofiber junctions, although the exact rectification metric differs among these studies [7,8,10].

Metal/semiconductor junctions are particularly interesting asymmetric systems because they combine dissimilar thermal transport materials with electrically active interfaces. In such structures, heat transfer across the interface can be affected by the interfacial barrier, carrier redistribution, and coupling between electronic and lattice degrees of freedom [2-4,10-16,22,24]. At the same time, Schottky contacts provide a convenient route for bias-dependent modulation of transport behavior [14,18,24]. These features make metal/n-type-semiconductor heterostructures promising candidates for studying the coupling between electrical rectification and direction-dependent heat transport [2-4,10-16,22-24].

The present work examines an Al/Mo/n-type Si heterostructure consisting of layers of Al, about 3 µm thick, and Mo, about 300 nm thick, on a 0.5 mm thick Si wafer. The thin Mo interlayer forms a Schottky junction with n-type Si. Molybdenum-silicon Schottky barriers have been studied extensively, providing a physically relevant basis for examining whether an electrically rectifying interface can also influence through-thickness thermal transport [14,19-21]. Relative to the extensive literature on electrical rectification in Schottky contacts [26], experimental studies directly examining directional thermal transport across practical metal/semiconductor stacks remain comparatively limited. Existing studies have mainly focused on thermal boundary resistance and interfacial thermal conductance, showing that heat transport can depend on interfacial structure and electronic properties, but direct demonstrations of appreciable through-thickness thermal rectification in practical Schottky heterostructures remain scarce [11-13,15,16,22,24].

In this work, when heat flows from the Si side toward the Al side, the direction is denoted as “Si-to-Al” or “heated from Si”. In this configuration, the Si side is the front side (hot side) and the Al side is the rear side (cold side). For the Si-to-Al heating configuration, the negative and positive terminals were connected to the hot Cu plate (n-Si side) and cold Cu plate (Al side), respectively, using either a DC power supply to apply a constant forward electrical current during thermal measurements (for bias-dependent characterizations) or a voltmeter to measure the open-circuit thermoelectric voltage (for Seebeck coefficient measurements), as schematically illustrated for the forward-bias configuration in Figure 1.

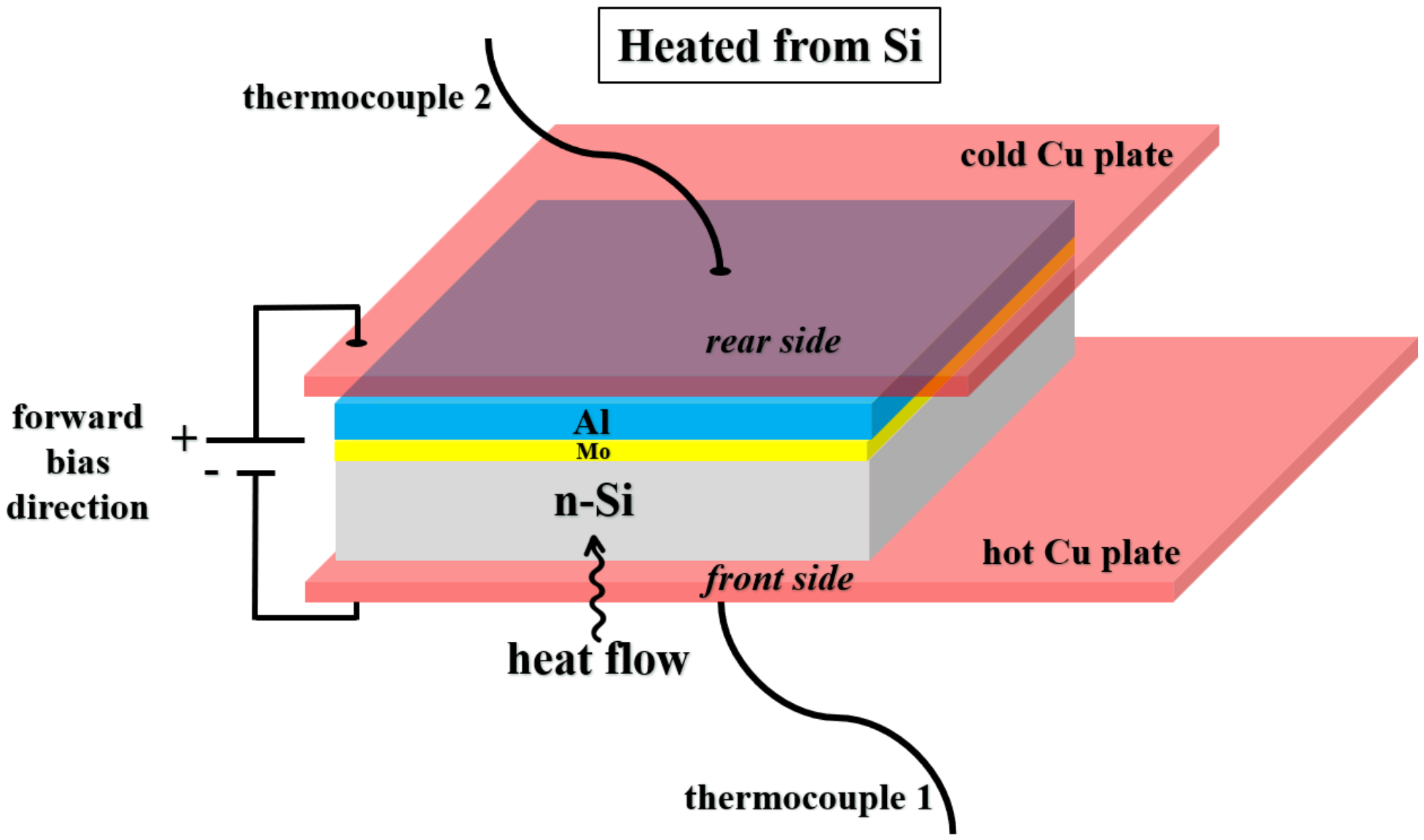

**Figure 1.** Schematic illustration of the Al/Mo/n-Si heterostructure showing the Si-to-Al heat-flow direction, front and rear sides, and the forward electrical bias direction.

The purpose of the present study was to characterize thermal and electrical transport in an Al/Mo/n-type Si Schottky heterostructure to assess its thermal rectification behavior.

## Experimental methods

### *Structural and compositional characterization*

This study utilized a commercial heterostructure (VS-409CNQ. PbF Series; Vishay Semiconductors). X-ray diffraction (XRD; X’Pert MPD, Philips) was performed at room temperature by stacking the device between glass slides to keep the individual chips flat and fixed during testing. Diffraction patterns were collected from both the metal side and the semiconductor side of the chips, and the patterns were indexed using X’Pert HighScore (Malvern Panalytical).

Backscattered scanning electron microscopy (SEM; PIONEER Raith 150 eLine Plus) was used to collect micrographs from the metal side, semiconductor side, and cross section of the heterostructure specimens. For cross-sectional imaging, the chips were scribed and snapped from the middle immediately prior to analysis. Energy-dispersive X-ray spectroscopy (EDS) maps were obtained from the metal side, semiconductor side, and cross section using the same instrument configuration. Multiple regions on each surface and across the cross section were examined to improve reproducibility and to obtain more reliable measurements of the layer thicknesses. The cross-sectional SEM and EDS analyses were used to evaluate the layer sequence, interfacial geometry, and thickness uniformity across the heterostructure.

X-ray fluorescence (XRF; Oxford X-Supreme 8000 X-ray Fluorescence Spectrometer) measurements were performed on 3-5 heterostructure specimens, and the reported compositions represent averages over multiple samples. For all XRF measurements, the metal side of each specimen was positioned facing the detector, and the analyses were conducted under an Ar inert gas atmosphere. The reported uncertainties correspond to standard errors calculated from repeated measurements on multiple specimens.

### *Electrical characterization*

Room-temperature electrical measurements were carried out on 3-5 heterostructure specimens using a multimeter. For forward direction resistance measurements, the negative probe was placed in contact with the n-type Si side and the positive probe was connected to the Al side. For reverse direction measurements, these probe connections were reversed. The thickness, width, and length of each specimen were measured individually, and the specimen area was estimated from the lateral dimensions assuming square or rectangular sample geometry. The room-temperature resistivity was then estimated according to $\rho = R\frac{A}{L}$, where $R$ is the measured resistance, $A$ is the specimen area, and L is the specimen thickness. The reported uncertainties correspond to standard errors obtained from measurements on multiple specimens (repeating the measurement on each specimen consistently resulted in the same value).

### *Thermal and thermoelectric measurement apparatus*

Thermal and thermoelectric measurements were carried out using a custom-built apparatus designed for both transient and steady-state through-thickness heat-transfer measurements under optional electrical bias. The apparatus consists of two copper plates that sandwich the specimen, a resistive heater used as the heat source, K-type thermocouples connected to a data acquisition system, two DC power supplies for thermal and electrical biasing, and a voltmeter for electrical measurements. During testing, heat was generated by applying a controlled DC voltage to the resistive heater, thereby producing a repeatable thermal gradient across the specimen by direct conductive heating. The K-type thermocouples were positioned at the hot and cold copper plates adjacent to the specimen, as illustrated in Figure 1. The temperature difference, $\Delta T$, was determined as $\Delta T = T_{hot\ side} - T_{cold\ side}$, where $T_{hot\ side}$ and $T_{cold\ side}$ represent the temperatures measured at the respective copper plates. The tests were performed in air; however, in order to minimize convective heat loss from the specimens, the apparatus was covered with quartz wool and alumina powder to thermally isolate the system. As a calibration check, the temperature differences measured between the two copper plates without a specimen present was nearly zero and was therefore neglected in the analysis.

For each directional heat-transfer test, the temperatures of both sides were recorded every 30 s, with at least three valid trials performed for each heat-flow direction. To minimize variations in specimen-plate thermal contact resistance, a consistent clamping configuration was maintained using the same ceramic-tipped cross-locking tweezers throughout the experiments. Between heating tests, the Cu plate surfaces were cleaned using sandpaper of the same grit to remove surface oxidation and maintain comparable surface roughness and contact conditions. The specimen surfaces were also gently cleaned between measurements. Preliminary experiments using Ag grease to reduce interfacial thermal resistance revealed that the measured thermal response was sensitive to the amount of grease applied; therefore, no thermal grease was used in the reported measurements. The specimen was deliberately removed and remounted between repeated trials to evaluate reproducibility under independently re-established contact conditions. For measurements in the opposite heat-flow direction, the specimen was flipped and the same mounting and measurement procedures were repeated. Occasional measurements affected by identifiable experimental instabilities, including fluctuations in heating power or improper specimen mounting, were excluded and repeated after the experimental conditions were corrected. The reported temperature error bars represent the standard deviations obtained from the repeated valid trials. The two copper plates were also connected to electrical probes. For forward-biased measurements, the hot Cu plate was connected to the negative terminal of the power supply and the cold Cu plate was connected to the positive terminal. For thermoelectric measurements, the same probes were connected to a voltmeter instead of the power supply.

At the beginning of each heating run ($t = 0$), both Cu plates were initially at approximately ambient temperature, corresponding to $\Delta T_0 \approx 0$ °C. A constant electrical power was applied to the resistive heater throughout each experiment. The transient and steady-state analyses were conducted using the same recorded temperature histories, with the former based on the rear-side temperature and the latter on the temperature difference between the hot and cold sides. The transient rear-side temperature response was used for apparent thermal diffusivity analysis. The rear-side temperature data were fitted using a sigmoidal function:

$$T(t) = T_{min} + \frac{T_{max} - T_{min}}{1 + e^{-c(t-\tau)}} \qquad (1),$$

where $T_{min}$, $T_{max}$, $c$ , and $\tau$ are the lower asymptote, the upper asymptote, the growth rate, and the characteristic apparent half-rise time, respectively. Equation (1) is an empirical sigmoidal function used to describe the measured transient rear-side temperature response. Based on the characteristic diffusion-time scaling of one-dimensional heat conduction, the apparent thermal diffusivity is taken to be proportional to $\frac{L^2}{\tau}$, where $L$ is the specimen thickness. Since the specimen thickness and experimental configuration were maintained when the heat-flow direction was reversed, the ratio of apparent thermal diffusivities was estimated from the inverse ratio of the fitted characteristic times, assuming comparable effective boundary conditions:

$$\frac{D_{Al-to-Si}}{D_{Si-to-Al}} = \frac{\tau_{Si-to-Al}}{\tau_{Al-to-Si}} \qquad (2).$$

For the steady-state analysis, the temperature difference between the hot and cold sides, $\Delta T(t) = T_{hot\ side}(t) - T_{cold\ side}(t)$, was determined from the same heating runs used in the transient analysis. Unlike Equation (1), which characterizes the rear-side temperature evolution, the following empirical exponential saturation function was used to estimate the limiting steady-state temperature difference:

$$\Delta T(t) = \Delta T_{\infty} - (\Delta T_{\infty} - \Delta T_0)\, e^{-\frac{t}{t_0}} \qquad (3),$$

where $\Delta T_{\infty}$, $\Delta T_0$, and $t_0$ are the steady-state temperature difference, the initial temperature difference, and a fitting parameter, respectively. The thermal conductivity can be estimated using $\dot{Q} = \kappa A \frac{T_{hot\ side} - T_{cold\ side}}{L}$, according to Fourier's law of thermal conduction, where $\dot{Q}$ is the heat flow, $\kappa$ is the thermal conductivity, $A$ is the area, and $L$ is the sample thickness. Since the same specimen geometry and applied heating conditions were used for both directions, the ratio of apparent thermal conductivities was estimated from the inverse ratio of the fitted steady-state temperature differences:

$$\frac{\kappa_{Al-to-Si}}{\kappa_{Si-to-Al}} = \frac{\Delta T_{\infty,\ Si-to-Al}}{\Delta T_{\infty,\ Al-to-Si}} \qquad (4).$$

### *Bias-dependent and thermoelectric measurements*

Bias-dependent thermal measurements were conducted using the same custom-built apparatus employed for the unbiased transient and steady-state tests. In these measurements, heat was applied in the Si-to-Al direction while a constant forward electrical current was simultaneously applied across the heterostructure using a separate DC power supply. The hot Cu plate was connected to the negative terminal of the power supply, and the cold Cu plate was connected to the positive terminal, corresponding to the forward-bias configuration used in this work. The temperatures of both sides were recorded during the biased heating cycle using the same data-acquisition procedure as in the unbiased measurements.

Thermoelectric measurements were performed using the same specimen mounting and thermal loading configuration, but the electrical probes connected to the Cu plates were attached to a voltmeter instead of a power supply. Under these conditions, the temperature gradient across the specimen generated an open-circuit voltage response. The effective Seebeck coefficient of the heterostructure was determined from the slope of a linear fit of the measured voltage difference as a function of the applied temperature difference [17].

## Results and discussion

### *Structural and compositional characterization*

Figure 2 shows the XRD patterns collected from the two opposite sides of the Al/Mo/n-Si heterostructure. The diffraction pattern obtained from the metal-facing side (Figure 2a) is dominated by peaks corresponding to face-centered cubic Al and body-centered cubic Mo, confirming the presence of the deposited metallic layers on the top surface. The strongest peaks in Figure 2a are indexed to Al (111), Al (200), Al (220), Al (311), and Al (222), together with Mo (110), Mo (200), Mo (211), and Mo (220). A weak peak near $2\theta \approx 28°$ is still visible in Figure 2a (marked by the blue arrow), corresponding to the strong Si (111) peak from the substrate. This is attributed to the finite X-ray penetration depth, which is sufficient for the Si substrate signal to remain detectable through the Al and Mo layers. The simultaneous observation of Al and Mo peaks is consistent with the nominal multilayer architecture, in which the Al overlayer is deposited on top of a thinner Mo interlayer supported by the Si substrate.

The diffraction pattern collected from the opposite side of the heterostructure (Figure 2b) is dominated by a single intense peak corresponding to the Si (111) substrate, consistent with the use of a single-crystalline Si (111) wafer. The absence of Al- or Mo-related peaks from this side indicates that the metallic layers remain confined to the opposite surface and that the back side of the specimen is governed by the crystallographic response of the Si wafer. Together, the two patterns confirm the strong structural asymmetry of the heterostructure across the thickness direction, which is a necessary feature for the direction-dependent thermal transport investigated in this work.

An additional broad low-angle background feature is visible in Figure 2a , which is attributed to the amorphous signal from the glass slides used to hold the small specimens during XRD measurements. The peak is not visible in Figure 2b due to the significantly higher Si peak. The broad background does not interfere with identification of the major crystalline peaks from the Al and Mo layers. Importantly, no additional crystalline peaks associated with secondary reaction products were evident within the detection limits of the measurement. Thus, the XRD results support the conclusion that the heterostructure consists of the intended Al/Mo metallic coating on one side of a single-crystalline Si substrate, with no evidence of unintended bulk crystalline phases.

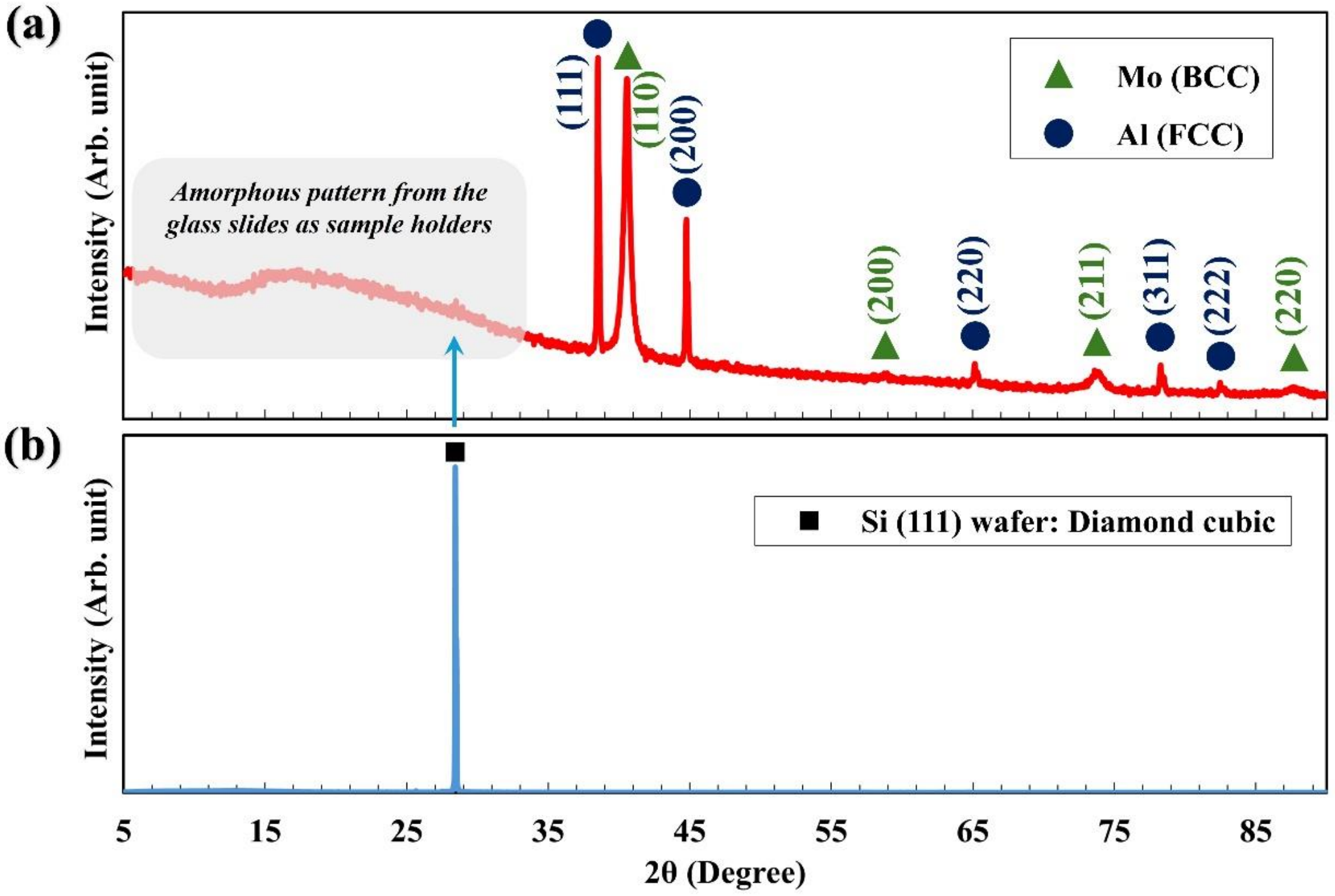

**Figure 2.** X-ray diffraction patterns collected with Cu Kα radiation from the two opposite sides of the Al/Mo/n-Si heterostructure: (a) metal-facing side and (b) Si-facing side. The metal-facing side is dominated by peaks from face-centered cubic Al and body-centered cubic Mo, while the Si-facing side is dominated by the Si (111) substrate peak. The weak Si (111) peak visible in (a) is attributed to the finite X-ray penetration depth through the thin metallic coating. No additional crystalline peaks associated with secondary phases were detected within the measurement limits.

Figure 2 confirms that the specimen is not the same material throughout the thickness, but rather a structurally asymmetric metal/interlayer/semiconductor stack. It shows that the two heat-flow directions pass through different material sequences and therefore represent distinct transport configurations.

Figure 3 reveals the layered cross-sectional morphology and spatially resolved elemental distribution of the Al/Mo/n-Si heterostructure. The cross-sectional SEM image shows a clear asymmetric multilayer configuration composed of a metallic coating on one side of the specimen and the Si substrate beneath it. The outermost region corresponds to the Al layer, appearing as the thicker metallic coating (~3 µm), while a much thinner intermediate region is attributed to the Mo interlayer (~300 nm), located between the Al coating and the Si substrate. This layer sequence is further supported by the corresponding EDS elemental maps provided in the Supplementary Material as Figure S1a for the metal side and Figure S1b for the Si side. The Al map shows a strong and continuous signal within the outer metallic region, confirming that Al is concentrated primarily in the top coating. In contrast, the Mo map is restricted to a much narrower band at the interface between the Al layer and the Si substrate, which is consistent with the intended device architecture, in which Mo forms the thin interfacial metal layer at the Si interface, while Al serves as the outer metallic overlayer. The Si map shows a strong signal throughout the substrate region and is clearly separated from the Al-rich outer layer, confirming that the semiconductor substrate remains the dominant constituent below the metallic stack. In addition, the carbon-rich region observed on one side of the image is attributed to the carbon tape used during specimen mounting for SEM/EDS analysis and therefore does not represent an intrinsic component of the heterostructure. The spatial separation of the Al, Mo, and Si signals indicates that the deposited layers remain compositionally distinct across the thickness direction, with no evidence from the mapping results of large-scale elemental intermixing that would obscure the intended multilayer architecture.

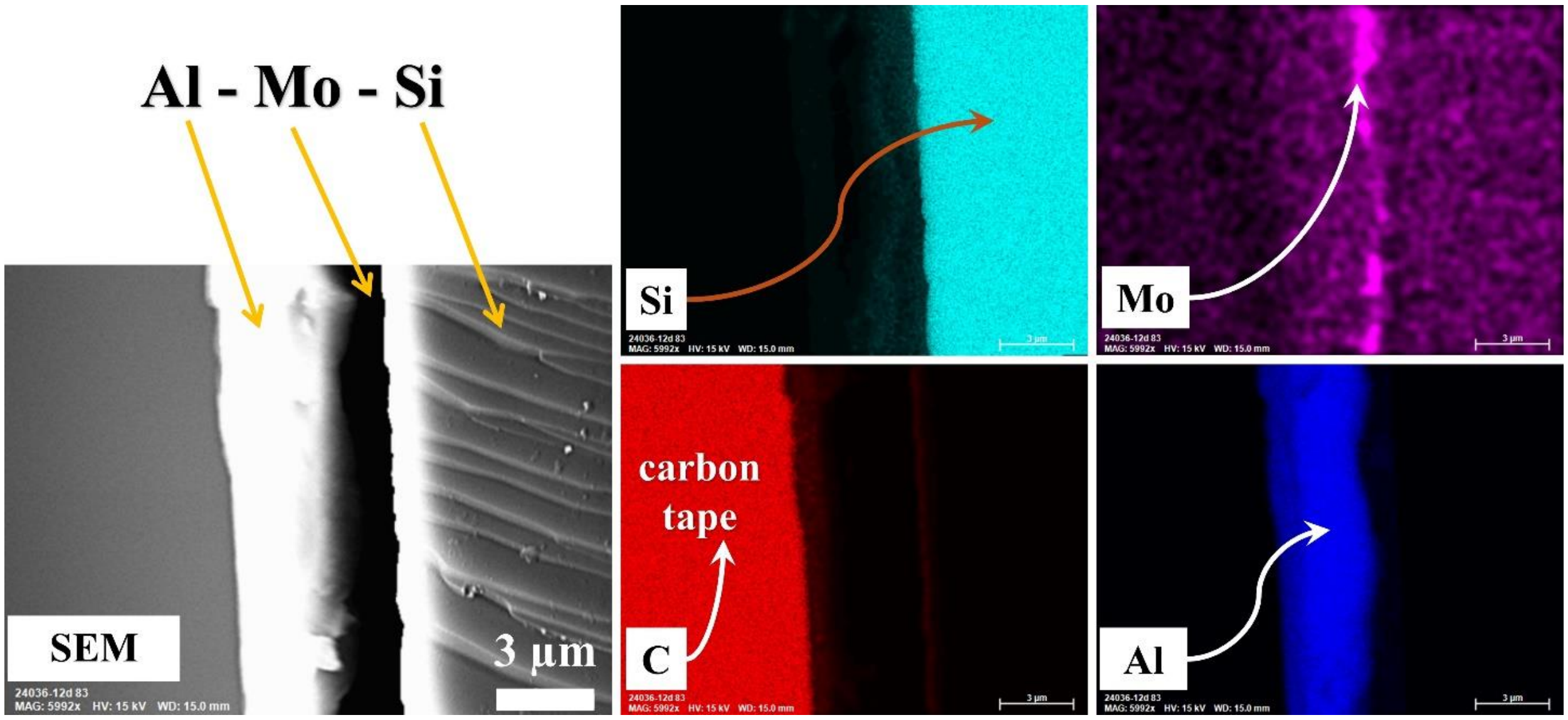

**Figure 3.** Cross-sectional SEM image and corresponding EDS elemental maps of the Al/Mo/n-Si heterostructure, showing the spatial distribution of Si, Mo, Al, and C. The layered architecture consists of an Al top coating, a thin Mo interlayer, and the Si substrate. The C-rich region arises from the carbon tape used for mounting during SEM/EDS analysis.

The average XRF composition measured from the metallic sides of the Al/Mo/n-Si heterostructure specimens were obtained and showed that the detected signal is dominated by Al. Quantitatively, the measured composition consists of 70.7 ± 1.9 wt% Al, 21.7 ± 1.9 wt% Si, and 0.44 ± 0.01 wt% Mo, with minor trace signals, primarily from Ar and some surface impurities, omitted for clarity. Five specimens were tested to assess data reproducibility, and the reported values represent the averages and standard errors of the mean. The predominance of Al is expected because the specimens were oriented with their metallic sides facing the detector, so the measurement was most strongly influenced by the Al overlayer. The presence of Si in a substantial amount indicates that the detected signal was not limited exclusively to the outermost metal coating and still included a contribution from the underlying Si substrate, consistent with the common XRF penetration depth of ~5 µm. In contrast, the much smaller Mo content is consistent with the fact that Mo is present only as a thin interfacial layer between the Al coating and the Si substrate. A detectable Ar signal of approximately 4-5 wt% was also observed, which is attributed to the inert Ar atmosphere used during XRF measurement and is commonly detected when analyzing small specimens. These quantitative XRF results are consistent with the cross-sectional SEM/EDS observations, which showed a relatively thick Al-rich outer layer, a much thinner Mo interfacial region, and the Si substrate beneath.

### *Electrical transport*

Table 1 shows a pronounced electrical asymmetry between the forward and reverse transport directions in the Al/Mo/n-Si heterostructure. The average measured resistance was $2.0 \pm 0.9$ kΩ in the forward direction and $7.9 \pm 2.3$ kΩ in the reverse direction. The values indicate a rectifying electronic transport, with the reverse resistance being approximately four times larger than the forward resistance. This directional difference is also reflected in the calculated resistivity values. Using an average specimen thickness of $0.46 \pm 0.02$ mm and an average contact area of $22.8 \pm 1.4$ $mm^2$, the corresponding resistivities were $95 \pm 40$ Ω m for the forward direction and $390 \pm 120$ Ω m for the reverse direction. The substantially lower resistance and resistivity under forward conditions are consistent with easier carrier transport across the metal/semiconductor junction, whereas the higher reverse values indicate stronger opposition to charge flow in the opposite direction due to the Schottky barrier. Such behavior is characteristic of an electrically rectifying junction rather than a symmetric ohmic structure. The difference between the forward and reverse transport responses, therefore, confirms that the Al/Mo/n-Si stack exhibits clear polarity-dependent electrical conduction, which is important for interpreting the coupled bias-dependent thermal transport behavior discussed later.

| Quantity | $R_{forward}$ (kΩ) | $R_{reverse}$ (kΩ) | Thickness (mm) | Area ($mm^2$) | $\rho_{forward}$ (Ω m) | $\rho_{reverse}$ (Ω m) |
| --- | --- | --- | --- | --- | --- | --- |
| **Avg. value** | **2.0 ± 0.9** | **7.9 ± 2.3** | **0.46 ± 0.02** | **22.8 ± 1.4** | **95 ± 40** | **390 ± 120** |

**Table 1.** Average electrical resistance and calculated resistivity of the Al/Mo/n-Si heterostructure for forward and reverse directions. Thickness and contact area values used for resistivity calculations are also listed. Reported values represent the mean ± standard error obtained from four specimens.

### *Transient thermal transport*

Figure 4 shows that the transient rear-side heating response depends on the direction of through-thickness heat flow in the Al/Mo/n-Si heterostructure. This analysis was performed over a hot-side temperature range extending from room temperature to approximately 100 °C. When the specimen was heated from the Si side and the rear-side temperature was monitored on the Al side, the rear-side response increased more rapidly and reached a higher temperature than in the opposite configuration. Specifically, the Al-side rear temperature rose from an initial value of about 12.3 °C and was well described by the sigmoidal fit $T_{Al}(t) = 12.3 + \frac{58.0}{1+e^{-0.02(t-77.0)}}$, with $R^2 = 0.99928$. In contrast, when the specimen was heated from the Al side and the rear-side temperature was monitored on the Si side, the response was slower and lower in magnitude, following $T_{Si}(t) = 11.1 + \frac{49.2}{1+e^{-0.01(t-90.1)}}$, with $R^2 = 0.99941$. The fitted characteristic half-rise times were $\tau \approx 77.0$ s for the Si-to-Al direction and $\tau \approx 90.1$ s for the Al-to-Si direction, indicating that the rear side responded more slowly when heat flowed from Al toward Si. The apparent thermal diffusivity in this analysis is inversely proportional to $\tau$. Hence, these fitted values indicate that the apparent diffusivity is direction-dependent. Using Equation 2, the apparent diffusivity ratio was estimated as $77.0/90.1 \approx 0.85$, which means that the apparent thermal diffusivity for heat flow from Al to Si is about 15% lower than that for heat flow from Si to Al. The error bars, taken as the standard deviations from repeated trials, remain relatively small throughout the measurement range, indicating good reproducibility of the transient response. These results show that the heterostructure does not behave as a thermally symmetric stack under transient heating, but instead exhibits a clear directional asymmetry in its apparent through-thickness heat-transport response.

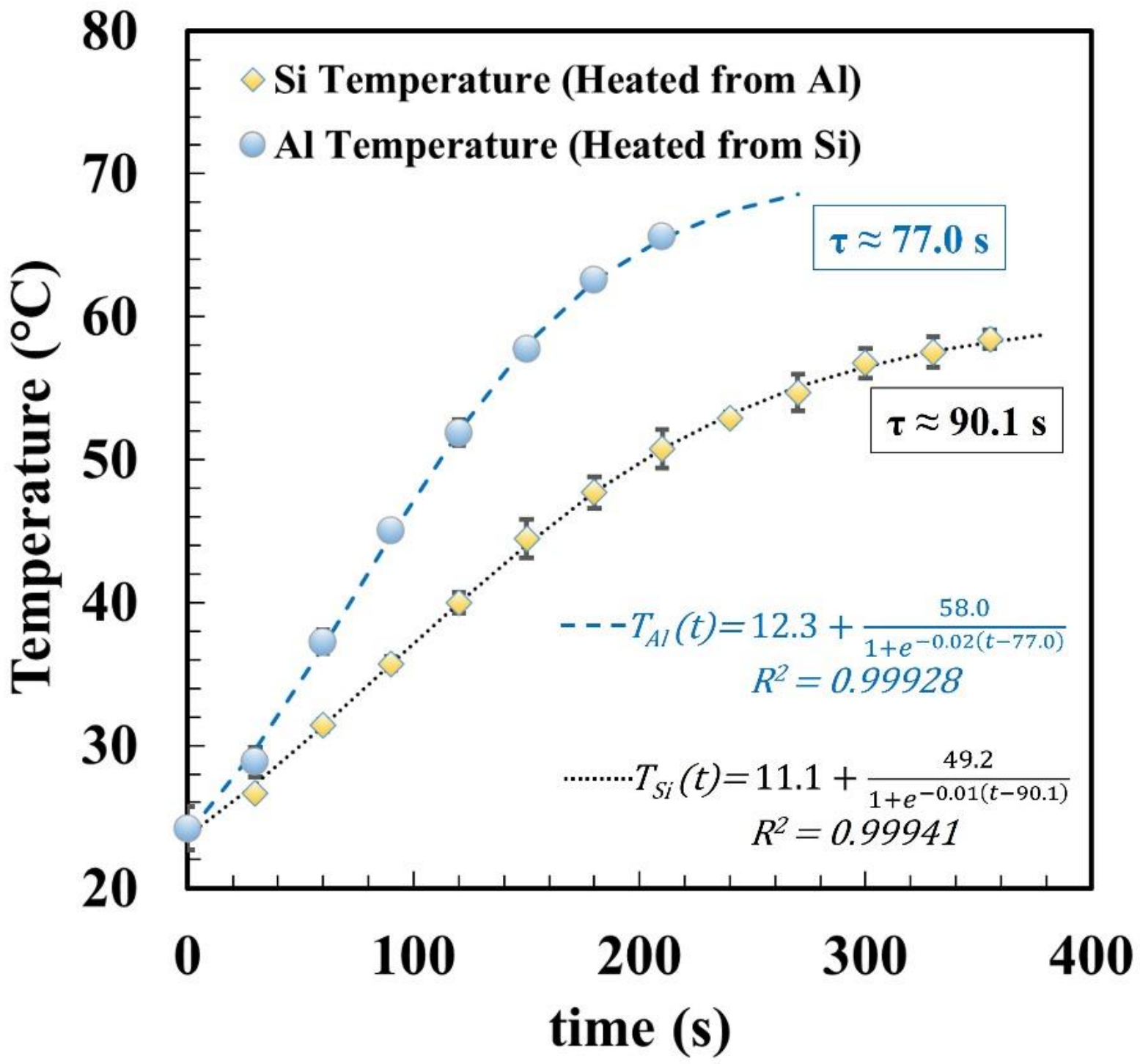

**Figure 4.** Transient rear-side temperature response of the Al/Mo/n-Si heterostructure for opposite through-thickness heat-flow directions over a hot-side temperature range from room temperature to approximately 100 °C. The plotted

points represent the measured rear-side temperatures recorded every 30 s, and the error bars correspond to the standard deviations from repeated trials. The dashed and dotted sigmoidal fits are used for extracting the characteristic half-times, yielding $\tau \approx 77.0$ s for the Si-to-Al direction and $\tau \approx 90.1$ s for the Al-to-Si direction. The larger $\tau$ value for heat flow from Al to Si indicates a lower apparent thermal diffusivity in that direction.

### *Steady-state thermal transport*

Figure 5 shows that the steady-state through-thickness thermal response of the Al/Mo/n-Si heterostructure was also direction-dependent. A larger temperature drop developed when heat flowed from Al to Si than in the opposite direction. Under otherwise identical heating conditions, the measured temperature difference, $\Delta T$, increased with time for both configurations and gradually approached a plateau, consistent with the establishment of steady-state heat flow across the specimen. When the specimen was heated from the Al side, the temperature difference was well described by the exponential fit $\Delta T(t) = 42.6 - 42.2\, e^{-\frac{t}{87.1}}$, with $R^2 = 0.99888$, yielding a steady-state value of $\Delta T_{\infty} \approx 42.6$ °C. In contrast, when the specimen was heated from the Si side, the measured response followed $\Delta T(t) = 36.3 - 36.2\, e^{-\frac{t}{62.4}}$, with $R^2 = 0.99881$, giving a lower steady-state value of $\Delta T_{\infty} \approx 36.3$ °C. Because the specimen geometry and applied heating conditions were unchanged when the specimen was flipped, this larger steady-state $\Delta T$ indicates a lower apparent through-thickness thermal conductivity in the Al-to-Si direction. On this basis, the apparent steady-state thermal conductivity for the Al-to-Si direction was estimated from Equation 4 to be approximately $36.3/42.6 \approx 0.85$ times that for the Si-to-Al direction, corresponding to a reduction of about 15%. The fitted time constants also differed between the two configurations, with characteristic values of 87.1 s for heating from Al and 62.4 s for heating from Si. This difference indicated that the system approached steady state more slowly when heat flowed from Al toward Si, another indication of lower thermal conductivity in this direction. The error bars, taken as the standard deviations from repeated trials, remained relatively small over the entire time range, confirming that the steady-state temperature response was reproducible. A similar reduction in apparent thermal conductivity for heat flow from Al to Si was also observed in the higher-temperature measurements shown in Figure S2. These measurements were performed over a hot-side temperature range from room temperature to approximately 150 °C with a higher data acquisition rate of 1 per second. These results showed that the heterostructure exhibited a clear directional asymmetry not only in its transient thermal response, but also in its steady-state apparent through-thickness thermal transport behavior. It should be noted that the measured directional differences represent apparent thermal transport properties, which may include contributions from the thermal contact resistances between the specimen and the Cu plates. Although consistent clamping, surface preparation, and repeated measurements were employed to minimize experimental variability, the Cu/Al and Cu/n-Si interfaces may exhibit different contact characteristics. Furthermore, variations in interfacial contact resistance associated with specimen repositioning cannot be completely excluded. Therefore, the observed ~15% directional asymmetry in apparent thermal conductivity and diffusivity may reflect contributions from both the intrinsic thermal response of the heterostructure and the external thermal contacts. The comparable ~15% directional differences in apparent thermal diffusivity and thermal conductivity are consistent with the relationship $D = \frac{\kappa}{\rho_m C_p}$, considering that the specific heat capacity of the specimen, $C_p$ and its mass density, $\rho_m$ are expected to remain approximately unchanged upon reversing the heat-flow direction. Reversing the heat-flow direction without disturbing the specimen-plate interfaces would help distinguish these contributions in future investigations.

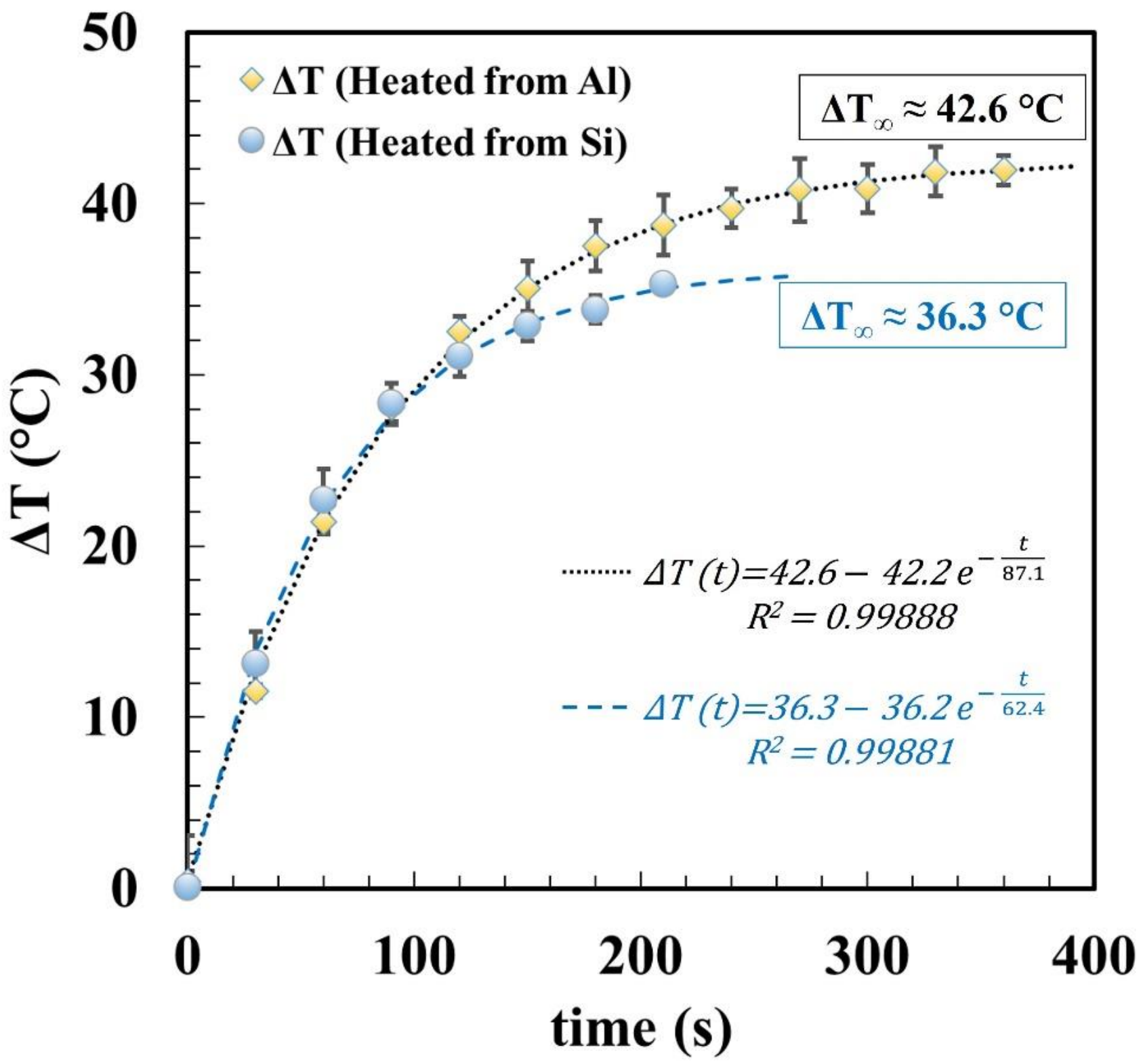

**Figure 5.** Time-dependent temperature difference, $\Delta T$, across the Al/Mo/n-Si heterostructure during steady-state through-thickness heat-transfer measurements for opposite heat-flow directions. The plotted points represent the measured $\Delta T$ values, and the error bars correspond to the standard deviations from repeated trials. The dashed and dotted curves are exponential fits used to estimate the steady-state temperature differences and characteristic response times, yielding $\Delta T_{\infty} \approx 42.6$ °C and 87.1 s for heat flow from Al to Si, and $\Delta T_{\infty} \approx 36.3$ °C and 62.4 s for heat flow from Si to Al. The larger steady-state $\Delta T$ for heat flow from Al to Si indicates a lower apparent through-thickness thermal conductivity in that direction.

### *Bias-dependent and thermoelectric measurements*

Figure 6 shows that the transient rear-side thermal response of the Al/Mo/n-Si heterostructure was altered when a constant forward electrical current was applied during heating from the Si side. Under forward-biased conditions, the rear-side Al temperature increased monotonically with time and was well described by the sigmoidal fit $T_{Al}(t) = 12.8 + \frac{46.5}{1+e^{-0.02(t-71.7)}}$, with $R^2 = 0.99900$, yielding a characteristic half-time of $\tau \approx 71.7$ s. The forward-biased Si-to-Al heating configuration retained the same overall sigmoidal transient form observed under unbiased conditions, but exhibited a lower characteristic time than that measured without bias ($\tau \approx 77.0$ s in Figure 4). The decreased characteristic time indicated a faster transient thermal response in the presence of forward electrical bias. Thus, the apparent thermal diffusivity for the unbiased Al-to-Si direction (which was ~ 15% lower than that of the unbiased Si-to-Al direction in Figure 4) was about 20% lower than that measured for the forward-biased Si-to-Al condition. At the same time, the measured voltage across the heterostructure under constant-current conditions decreased continuously as heating progressed, falling from approximately 280 mV at the beginning of the measurement to about 150 mV after ~270 s. This decrease indicates a reduction in the overall effective electrical resistance of the heterostructure as its temperature increased. However, because the measured voltage represents the response of the entire Al/Mo/n-Si stack, the observed variation may include contributions from the temperature-dependent electrical resistivities of the constituent layers, particularly n-Si, as well as changes in carrier transport across the Mo/n-Si Schottky interface and electrical contacts. Therefore, although the voltage decrease is consistent with thermally enhanced electrical transport, it cannot be attributed exclusively to the Schottky junction. The error bars for both temperature and voltage remained small throughout the measurement range, confirming good reproducibility of the coupled biased response. These results indicated that the transient thermal transport across the Al/Mo/n-Si stack was not only direction-dependent, but also sensitive to the presence of an applied electrical bias, consistent with coupling between heat transfer and the electrically rectifying metal/interlayer/semiconductor junction.

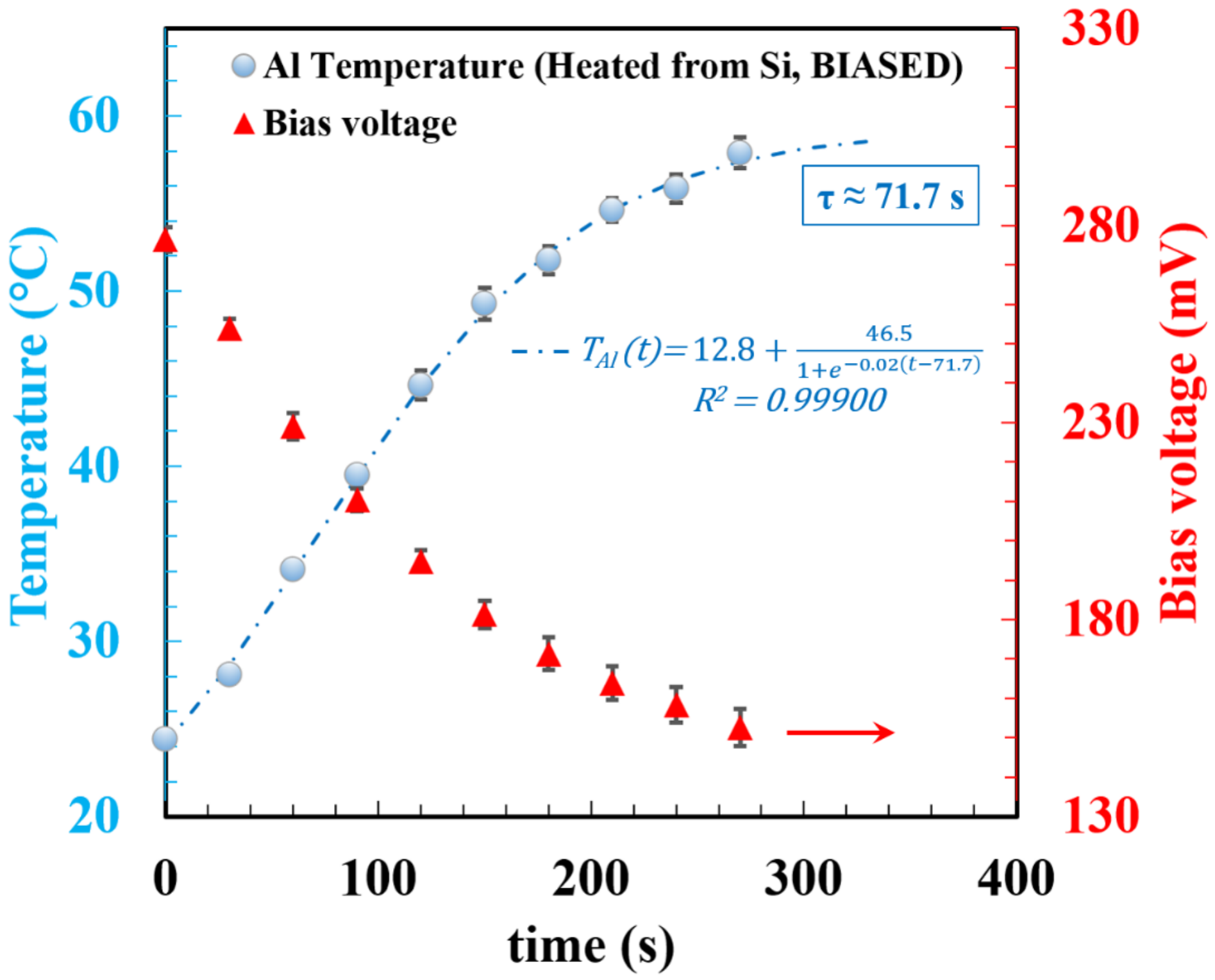

**Figure 6.** Transient rear-side temperature response of the Al/Mo/n-Si heterostructure under an applied constant forward electrical current during Si-to-Al through-thickness heating. The plotted temperature points represent the measured rear-side Al temperatures, while the red triangles correspond to the simultaneous bias voltage under current-controlled conditions. The dashed curve is a sigmoidal fit to the rear-side temperature data, yielding $\tau \approx 71.7$ s with $R^2 = 0.99900$. The measured bias voltage across the heterostructure decreased with time under constant-current heating conditions.

Figure 7 shows that the Al/Mo/n-Si heterostructure generates a measurable thermoelectric voltage under an applied through-thickness temperature difference. The $\Delta V$-versus-$\Delta T$ response had a negative slope. As the temperature difference increased from 0 to approximately 45 °C, the measured voltage decreased from about 600 μV to values near 100 μV. A linear fit to the data gave $\Delta V = -12.4\ \Delta T + 538$, with $R^2 = 0.936$, corresponding to an apparent Seebeck coefficient of approximately -12.4 μV/K. The nonzero intercept at $\Delta T=0$ is attributed to a small constant offset in the measurement system, lead-related thermoelectric offset, or baseline voltage in the wiring, rather than to an intrinsic Seebeck response of the heterostructure. The negative sign indicated that the thermoelectric response was dominated by electron-type transport, consistent with the n-type Si substrate in the heterostructure [25]. Although the data showed an overall decreasing trend in $\Delta V$ with increasing $\Delta T$, the scatter and partial flattening of the response at larger temperature differences indicated that the system was approaching a steady-state plateau under conditions where both the Seebeck response and $\Delta T$ vary only weakly. More generally, this departure from ideal linearity may also reflect the influence of the multilayer architecture and the metal/interlayer/semiconductor junction, which can introduce additional temperature-dependent contributions from the constituent layers and interfaces. Overall, the measured response confirmed that the heterostructure exhibited a detectable thermoelectric effect under through-thickness thermal loading, with the negative slope consistent with electron-dominated transport arising primarily from the n-type Si substrate, further supporting coupling between thermal and electronic transport in the Al/Mo/n-Si system.

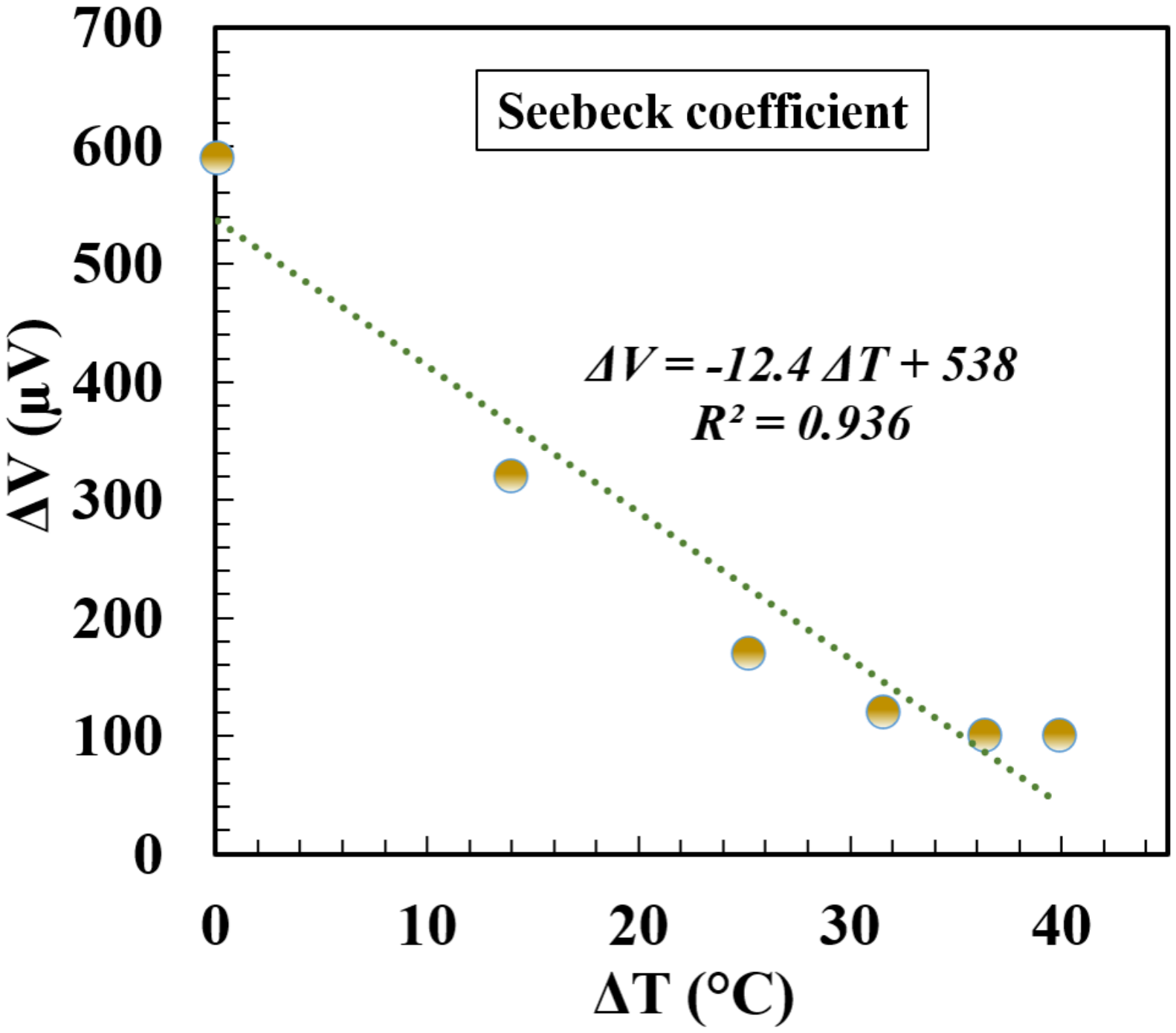

**Figure 7.** Thermoelectric voltage difference, ΔV, as a function of through-thickness temperature difference, ΔT, measured for the Al/Mo/n-Si heterostructure. The negative slope indicates electron-dominated thermoelectric transport, primarily associated with the n-type Si substrate. The partial flattening of the response at larger ΔT indicates that the system is approaching a steady-state plateau, where both the Seebeck response and ΔT vary only weakly.

## Conclusions

An Al/Mo/n-Si heterostructure was evaluated as a model Schottky-based platform for studying direction-dependent thermal transport under unbiased and forward-biased conditions. Structural and compositional characterization confirmed the intended asymmetric layered architecture, consisting of an approximately 3 μm thick Al overlayer and an approximately 300 nm thick Mo interlayer on n-type Si. Room-temperature electrical measurements showed pronounced rectifying behavior, with the reverse direction resistance and resistivity being approximately four times greater than the corresponding forward direction values, consistent with an electrically active metal/semiconductor junction. Under unbiased conditions, both transient and steady-state thermal measurements demonstrated clear thermal rectification. The apparent thermal diffusivity and apparent thermal conductivity for Al-to-Si heat flow were each approximately 15% lower than those for Si-to-Al heat flow. In addition, the apparent thermal diffusivity for unbiased Al-to-Si heat flow was about 20% lower than that measured for forward-biased Si-to-Al heat flow, indicating that the thermal response can be further modified by electrical bias. Thermoelectric measurements yielded an effective Seebeck coefficient of approximately -12 μV/K, with the negative sign consistent with electron-dominated transport arising primarily from the n-type Si substrate. Together, these results demonstrated that an asymmetric Schottky heterostructure could exhibit measurable coupling between electrical rectification, thermoelectric response, and direction-dependent through-thickness heat transport. More broadly, this work supported the potential of bias-tunable metal/semiconductor heterostructures as practical platforms for thermal rectification and heat-flow control in solid-state systems.

## Supplementary Material

See the supplementary material for surface EDS maps and spectra collected from the Al- and Si-facing sides of the heterostructure and for higher-temperature steady-state through-thickness heat-transfer measurements with increased acquisition rate.

## Acknowledgements

The authors acknowledge Advanced Materials Characterization Core and the Materials Research Center of the Missouri University of Science and Technology for providing the facilities and resources used in this work. The authors are grateful to Dr. Eric Bohannan, Dr. Jeremy Watts, and Mr. Brian Porter at Missouri S&T for the helpful support and discussion with XRD, thermal analyses, and XRF. The authors thank Drs. Xiomara Campilongo, Simon Divilov, Hagen Eckert, Paolo De Angelis, and Scott Thiel from Duke University for their fruitful discussion. This research was supported by the Office of Naval Research under Awards No. N00014-24-1-2768 and N00014-24-1-2237.

## Statements and Declarations

The authors have no conflicts to disclose.

## Contributions

**A. Sarikhani** (Conceptualization, Methodology, Visualization, Validation, Writing - original draft, Data curation), **G. E. Hilmas** (Conceptualization, Supervision, Validation, Writing - review & editing), **D. W. Lipke** (Conceptualization, Validation, Writing - review & editing), **D. Wolfe** (Conceptualization, Writing - review & editing), **S. Curtarolo** (Methodology, Conceptualization, Writing - review & editing), **S. J. Dillon** (Conceptualization, Writing - review & editing), **A. Mirzaei** (Conceptualization, Writing - review & editing), **Y. S. Hor** (Methodology, Validation, Writing - review & editing), **W. G. Fahrenholtz** (Conceptualization, Methodology, Supervision, Validation, Writing - review & editing).

## Data Availability

The data that support the findings of this study are available from the corresponding author upon request.

# ***Supplementary Material***

## *S1. Surface EDS maps and spectra of the Al and Si sides*

Figure S1 further supports the compositional asymmetry of the Al/Mo/n-Si heterostructure by showing surface EDS maps and spectra collected from the two opposite sides of the specimen. The metal side is dominated by a strong Al signal, whereas the opposite side is dominated by Si, confirming that the Al-rich metallic coating remains confined to one surface while the Si substrate defines the other.

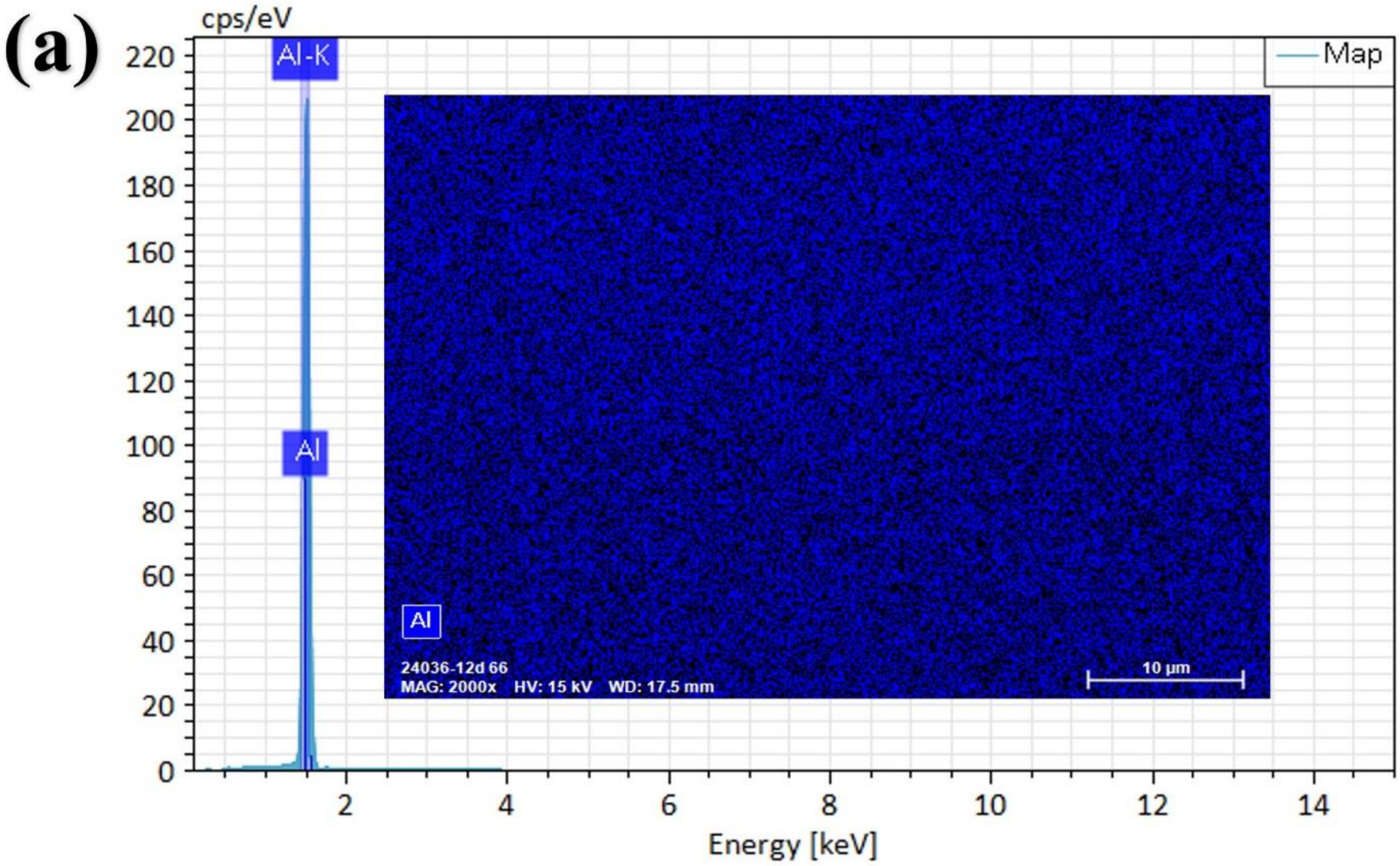

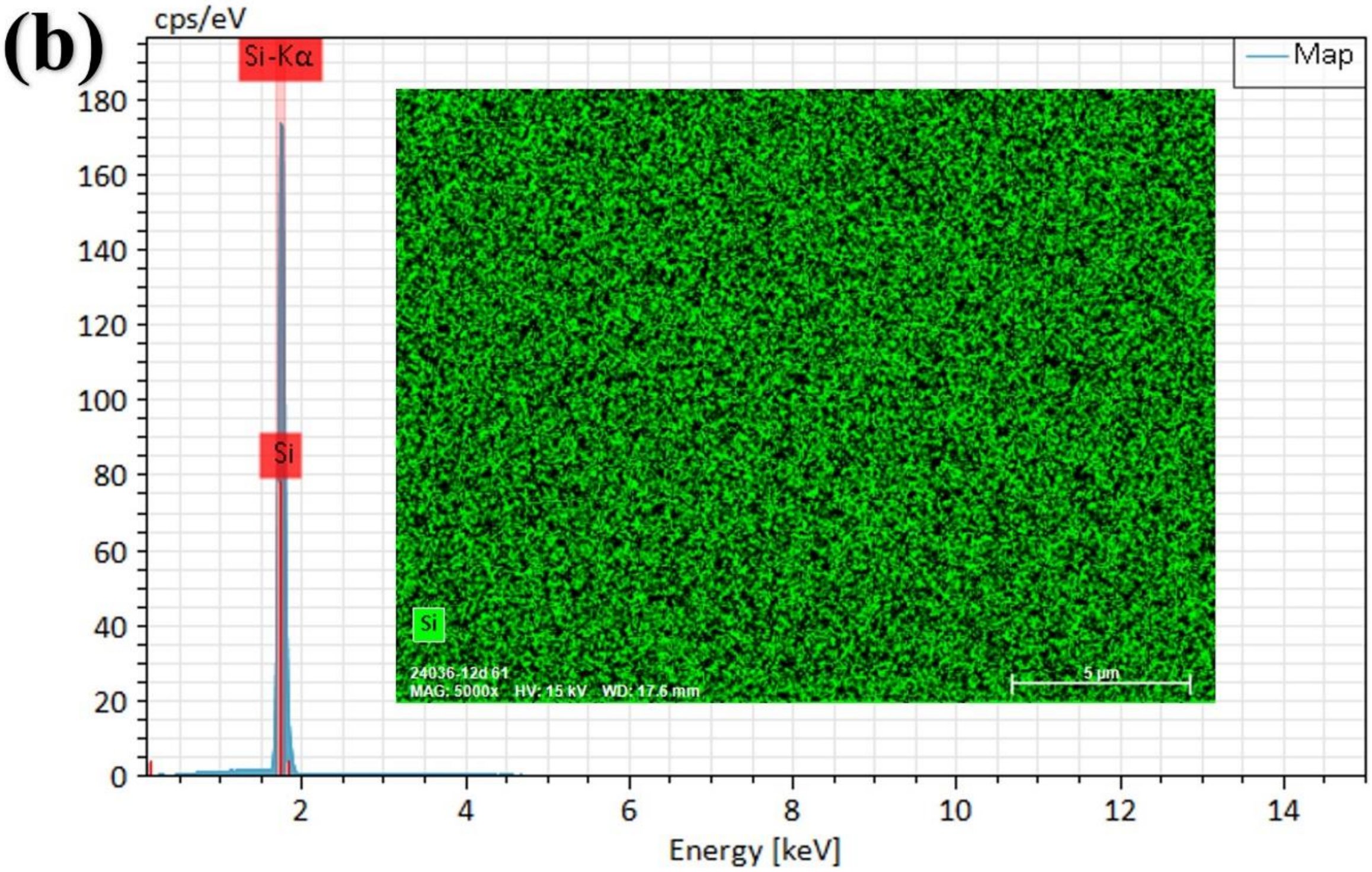

**Figure S1.** Surface EDS spectra and corresponding elemental maps collected from the two opposite sides of the Al/Mo/n-Si heterostructure: (a) metal side, showing a dominant Al signal and Al-rich map, and (b) Si side, showing a dominant Si signal and Si-rich map. These results further confirm the compositional asymmetry of the heterostructure across its thickness direction.

## *S2. Higher-temperature steady-state thermal response with increased acquisition rate*

Figure S2 confirms that the direction-dependent steady-state thermal response of the Al/Mo/n-Si heterostructure persists under a higher hot-side temperature range and finer temporal resolution. In these measurements, the hot-side temperature extended from room temperature to approximately 150 °C, the temperature difference was recorded at a higher acquisition rate of 1 point per second, and the specimen was held longer under near-steady-state conditions to verify response consistency. Under these conditions, the steady-state temperature difference remained larger for Al-to-Si heat flow than for Si-to-Al heat flow. Based on the ratio $\frac{\Delta T_{\infty,\ Si-to-Al}}{\Delta T_{\infty,\ Al-to-Si}} \approx 0.8$, the apparent through-thickness thermal conductivity for Al-to-Si heat flow was approximately 20% lower than that for Si-to-Al heat flow. The error bars represent the standard errors of the mean obtained from multiple trials.

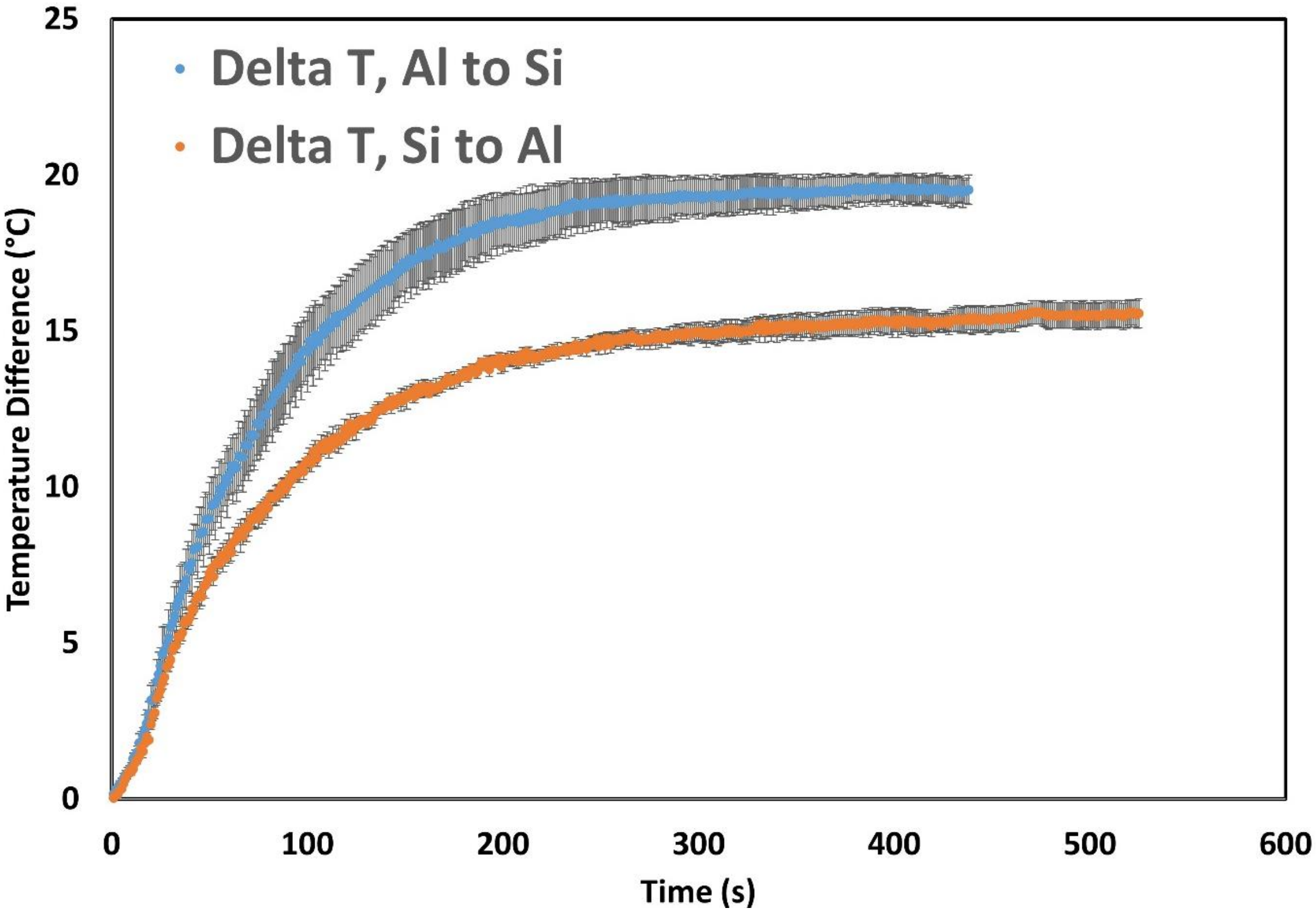

**Figure S2.** Time-dependent temperature difference, $\Delta T$, across the Al/Mo/n-Si heterostructure during steady-state through-thickness heat-transfer measurements for opposite heat-flow directions over a higher hot-side temperature range from room temperature to approximately 150 °C. The data were recorded at a rate of 1 point per second, and the longer hold near steady state was used to confirm measurement consistency. The larger steady-state $\Delta T$ for Al-to-Si heat flow indicates a lower apparent through-thickness thermal conductivity in that direction; based on the steady-state $\Delta T$ ratio of approximately 0.8, the apparent thermal conductivity for Al-to-Si heat flow was about 20% lower than that for Si-to-Al heat flow. Error bars represent the standard errors of the mean from multiple trials.